\documentclass[11pt,a4paper]{article}
\usepackage[margin=28mm,top=25mm,bottom=24mm,headheight=14pt]{geometry}
\usepackage[T1]{fontenc}
\usepackage{lmodern,amsmath,amssymb,amsthm,booktabs,microtype,xcolor}
\definecolor{navy}{HTML}{123551}
\definecolor{pine}{HTML}{006955}
\usepackage[colorlinks=true,urlcolor=pine,linkcolor=navy,citecolor=pine,
pdfauthor={Gueorgui Maissouradze},pdftitle={Morse indices and angular momentum of the Newtonian figure-eight}]{hyperref}
\newcommand{\R}{\mathbb R}

\newcommand{\T}{^{\mathsf T}}
\newcommand{\IT}{^{-\mathsf T}}
\newcommand{\dd}{\,\mathrm d}
\newcommand{\I}{\mathrm I}
\newcommand{\tr}{\operatorname{tr}}
\newcommand{\ind}{\operatorname{ind}}
\newcommand{\nul}{\operatorname{nul}}
\newcommand{\Sop}{\mathcal S}
\newcommand{\Hop}{\mathcal L}
\newcommand{\eps}{\varepsilon}
\newcommand{\Rop}{\mathcal R}
\newcommand{\avg}[1]{\langle #1\rangle}
\newcommand{\arx}[1]{\href{https://arxiv.org/abs/#1}{arXiv:#1}}
\newcommand{\doi}[1]{\href{https://doi.org/#1}{doi:#1}}
\newcommand{\M}{\mathcal M}
\newcommand{\A}{\mathcal A}
\newcommand{\pair}[2]{\langle #1,#2\rangle}
\newtheorem{theorem}{Theorem}
\newtheorem{lemma}[theorem]{Lemma}
\newcommand{\authorline}{Gueorgui Maissouradze}
\begin{document}
\setlength{\abovedisplayskip}{7pt}\setlength{\belowdisplayskip}{7pt}
\thispagestyle{plain}
\noindent\textcolor{pine}{\small\sffamily\bfseries CELESTIAL MECHANICS \hfill 12 DECEMBER 2026}
\par\vspace{3mm}
{\noindent\color{navy}\LARGE\bfseries Morse indices and angular momentum\\[3pt]of the Newtonian figure-eight\par}
\vspace{1.8mm}
\noindent{\large\color{pine}\authorline}\par\vspace{1.8mm}
\noindent\textbf{Abstract.}
For the equal-mass Newtonian figure-eight the fixed-period action has
Morse index seven on spatial loops with fixed centre of mass. Five negative
directions are vertical and two are planar. Choreography leaves one negative
direction. In both spaces the kernel consists of time translation and three
rotations. We prove an analytic lower bound on the vertical index and use
integer interval arithmetic to obtain the exact count $6m-1$ on every
$m$-fold traversal. Three distinct angular momentum slopes classify nearby
relative choreographies by their rotation axes. Two slopes are negative
and one is positive. In increasing order of slope the branches have full
indices seven, eight and nine, and choreographic indices one, two and three.
In a different rotating frame, near frequency $3/2$, the orbit continues
as an index-one saddle. Its critical value has second derivative in
$(19.97380,19.97381)$ at that frequency in the single-body normalization.

\section{The variation spaces}
Consider a planar, collision-free, $T$-periodic solution of
\[
  \ddot q_i=\sum_{j\ne i}\frac{q_j-q_i}{r_{ij}^3},\qquad
  r_{ij}=|q_i-q_j|,\qquad \sum_{i=1}^3 q_i=0.
\]
The three masses and the gravitational constant are one. A \emph{choreography}
satisfies $q(t+T/3)=Cq(t)$ for a three-cycle $C$ of the labels. Whether a vertical
perturbation respects this relation affects even the lowest part of the spectrum.

Let $E=\{z\in\R^3:\sum_i z_i=0\}$ with the Euclidean metric. Write $K(t)$
for the symmetric operator on $E$ specified by
\[
 z\T K(t)z=\sum_{i<j}r_{ij}^{-3}(z_i-z_j)^2.
\]
Along a vertical field the second derivative of an inverse distance contributes
$-r_{ij}^{-3}(z_i-z_j)^2$. Hence on $H^1_{\rm per}([0,T],E)$ the second variation
of the action with integrand $\tfrac12\sum_i|\dot q_i|^2+\sum_{i<j}1/r_{ij}$ is
\begin{equation}\label{qform}
 Q(z)=\int_0^T (|\dot z|^2-z\T Kz)\dd t,\qquad
 \Hop=-\partial_t^2-K(t).
\end{equation}
The operator has periodic $H^2$ domain with matching first derivatives.
The norm is physical $L^2(\dd t)$. The bounded potential and compact inclusion
of the form domain give discrete spectrum. The index counts negative
eigenvalues with multiplicity. Nullity means dimension of the kernel.
The centre constraint holds at each time. Sections~2--8 concern vertical
fields. Section~\ref{sec:rot} studies a rotating frame. Section~\ref{sec:fullplanar}
adds the planar directions. Sections~\ref{sec:branch}--\ref{sec:frame}
link these counts to continuation under rotation.

\newpage
\section{An analytic lower bound}
Barutello and Terracini \cite{bt} study the global action minimum under a simple
choreography constraint. Here a local test detects descent at any solution in
a class specified by its distances. The test requires neither angular momentum
zero nor knowledge of the orbit's shape.

\begin{theorem}\label{th:bound}
Let the solution in Section~1 be a choreography, and suppose its pair distances
are not identically one common constant. Then the index on choreographic
vertical fields is at least one. If each labelled distance satisfies $r_{ij}(t+T/2)=r_{ij}(t)$, the index
on the orthogonal complement of those fields is at least four.
\end{theorem}

\begin{proof}
Put $\omega=2\pi/T$. Let $\avg{f(r)}$ denote the average under the uniform
choice of one of three pairs and uniform time in $[0,T]$. Each $q_i$ has zero
time average by choreography and the centre-of-mass condition.
Integrating the equations against $q_i$ and summing, then using Wirtinger's
inequality and $\sum_{i<j}r_{ij}^2=3\sum_i|q_i|^2$, gives
\[
 3\avg{r^{-1}}
 =\frac1T\int_0^T\sum_i|\dot q_i|^2\dd t
 \ \ge\ \frac{\omega^2}T\int_0^T\sum_i|q_i|^2\dd t
 =\omega^2\avg{r^2}.
\]
For two independent samples $r,\tilde r$, the product
$(r^2-\tilde r^2)(r^{-3}-\tilde r^{-3})$ is nonpositive and is strictly negative
with positive probability. Expanding its expectation gives
$\avg{r^{-1}}<\avg{r^2}\avg{r^{-3}}$. Thus
\begin{equation}\label{trace}
 \frac1T\int_0^T\tr_E K(t)\dd t
 = 6\avg{r^{-3}}>2\omega^2 ,
\end{equation}
since each pair contributes a rank-one form with trace $2r_{ij}^{-3}$.

Orient the plane $E$ so that $C$ is rotation by $2\pi/3$. With $R_\theta$
denoting rotation in this plane, consider
$V_\pm=\{t\mapsto R_{\pm\omega t}u:u\in E\}$.
On either plane the trace of $Q/T$ in orthonormal $u$-coordinates is
$2\omega^2-T^{-1}\int_0^T\tr_E K\dd t<0$. The unitary map
$z\mapsto C^{-1}z(\cdot+T/3)$ preserves $Q$. It fixes $V_+$ and acts as a
nontrivial rotation of order three on $V_-$. Thus $V_+$ supplies a negative
choreographic line. On $V_-$ the restricted form is scalar, hence negative
definite. Averaging the symmetry shows that $V_-$ is orthogonal to the fixed
space for both $L^2$ and $Q$.

The two-dimensional space of constants in $E$ is likewise orthogonal to
the fixed space and strictly negative. Under the half-period hypothesis,
translation by $T/2$ preserves $Q$ and acts with opposite signs on constants
and first harmonics. Their cross terms vanish. This supplies four mutually
compatible negative directions outside the choreography space.
\end{proof}

The exclusion of equal constant distances is necessary for the first
conclusion. For a once-traversed rotating equilateral triangle,
$K=\omega^2\I$ on $E$ and choreographic fields have zero mean, so
Wirtinger's inequality gives $Q\ge0$ on them.

\newpage
\section{A sharp example}\label{sec:main}
Fix the position from Roberts \cite{roberts} and write $w=(u,v)$. Initial data are
\begin{equation}\label{data}
 \begin{split}
 p&=(0.97000435669734,-0.24308753153583),\\
 q(0)&=(p,-p,0),\qquad \dot q(0)=(w,w,-2w).
 \end{split}
\end{equation}
At time $s$ put $a=q_1(s)$, $d=q_2(s)-q_3(s)$, with dots denoting time
derivatives. The three unknowns $(u,v,s)$ are fixed by
\begin{equation}\label{shoot}
 \Phi=(a\cdot d,\ a\cdot\dot a,\ d\cdot\dot d)=0,\qquad
 B=c+[-10^{-8},10^{-8}]^3 ,
\end{equation}
where $c=(0.4662036857204371,0.4323657304605906,0.5271594985771543)$.
All input decimals are exact. Put $J=(12)$, $P=(23)$ and
$G=PJ$, acting as $Gz=(z_2,z_3,z_1)$. Two symmetries on period $12s$ are
\[
   (\Sop z)(t)=G^{-1} z(t+2s),\qquad (\Rop z)(t)=Jz(-t).
\]

\begin{theorem}[Computer-assisted]\label{th:main}
There is a unique zero of \eqref{shoot} in $B$. Its solution has least
labelled period $T=12s$. Choreographic variations satisfy $\Sop^2 z=z$.
Table~\ref{tbl:full} lists the entire vertical spectrum through $7.99$.
The index is five and the kernel consists precisely of two infinitesimal
tilts. Choreographic fields have index one. Among these, imposing
$\Rop z=-z$ and $L^2$ orthogonality to both tilts gives
\[
 \inf_{z\ne0}\frac{Q(z)}{\|z\|_{L^2}^2}\in(13.223,13.229).
\]
On all vertical fields of period $12ms$, $m\ge1$ an integer, the index is
$6m-1$ and the nullity is two.
\end{theorem}

\begin{center}
\begin{minipage}{.97\linewidth}
\refstepcounter{table}\label{tbl:full}
\centering\small
\begin{tabular*}{\linewidth}{@{\extracolsep{\fill}}rcccc@{}}
\toprule
Position & Eigenvalue & $\Sop$ phase & $\Rop$ parity & Choreography\\
\midrule
1        & $(-3.618,-3.616)$ & $-1$ & $+$ & yes\\
2, 3     & $(-3.514,-3.512)$ & $e^{\pm 2\pi i/3}$ & both & no\\
4, 5     & $(-2.271,-2.268)$ & $e^{\pm \pi i/3}$ & both & no\\
6, 7     & $0$               & $+1,-1$ & $-,-$ & yes\\
8        & $(1.832,1.834)$   & $+1$ & $+$ & yes\\
9, 10    & $(1.858,1.860)$   & $e^{\pm 2\pi i/3}$ & both & no\\
11, 12   & $(5.972,5.975)$   & $e^{\pm \pi i/3}$ & both & no\\
13, 14   & $(6.536,6.539)$   & $e^{\pm \pi i/3}$ & both & no\\
\bottomrule
\end{tabular*}
\par\smallskip\raggedright
\textbf{Table \thetable.} Brackets are open. A conjugate pair represents one
double eigenvalue. Its two real reversal parities refer to the real plane,
since $\Rop$ interchanges the complex lines.
\end{minipage}
\end{center}

\paragraph{Related work.}
The original variational construction \cite{cm} and the uniqueness problem
considered in \cite{stav} impose planar symmetries. For symmetry-sector indices see also \cite{hu}. The numerical planar
index in \cite{ffo,berti} is two. Other approaches include spatial bifurcation
analysis \cite{fo} and broken-geodesic counts for planar orbits \cite{sonny}.
Here the calculation separates the two blocks of the continuous Hessian.
None of these index statements alone decides nonlinear stability.

\newpage
\section{Closing the orbit and splitting the operator}\label{sec:close}
Section~\ref{sec:shooting} proves the assertion about the box $B$. It also
shows that on $(0,s]$ the oriented area is positive and all pair distances
are bounded away from zero. At the root, put $L$ equal to reflection in
the line through $a$ and set $R=-L$. The centre of mass gives
$q_{2,3}(s)=(-a\pm d)/2$. The equations in \eqref{shoot} give $d\perp a$,
$\dot a\perp a$, $\dot d\parallel a$. Consequently
\begin{equation}\label{sym}
 q(-t)=-Jq(t),\qquad q(2s-t)=PLq(t),\qquad q(t+2s)=GRq(t).
\end{equation}
The first two identities follow by matching both position and velocity at
$0$ and $s$ respectively and applying uniqueness. The third follows by
composition. Label and spatial operations commute.

These isometries extend the arc to a regular periodic solution with
$q(t+4s)=G^2q(t)$ and $q(t+6s)=Rq(t)$. The collinear configurations
(syzygies) occur precisely at multiples of $2s$. A labelled period must
carry the body at the origin at time zero back to the origin at a syzygy,
so must be a multiple of $6s$. The reflection $R$ changes the noncollinear
configuration at $s$, giving least period $12s$. All distances are
half-periodic, so Theorem~\ref{th:bound} applies.

\paragraph{Exact zero modes.}
Write $X(t):\R^2\to E$ for the matrix whose $i$-th row is $q_i(t)\T$.
Then $X''=-KX$ and $X(t+2s)=GX(t)R$. Both columns of $X$ belong to
$\ker\Hop$ and are independent at time $s$. They describe tilts of the
orbital plane. The two eigenlines of $R$ give one column combination
in each real phase of $\Sop$, both having $\Rop$ parity $-1$.

\paragraph{Shorter intervals.}
The covariance of $K$ under relabelling and invariance under spatial
isometries imply that $\Sop$ and $\Rop$ are unitary symmetries of
$\Hop$, with $\Sop^6=\Rop^2=\I$ and $\Rop\Sop\Rop=\Sop^{-1}$. In the variable
$\tau=t/s$, let $W_\sigma$ and $U_\sigma$, $\sigma=\pm1$, denote the
eigenspaces of $\Sop^3$ and $\Sop$ respectively. Restricting fields gives
\[
 \begin{array}{cll}
 W_\sigma&[0,6]&z(6)=\sigma z(0),\\
 U_\sigma&[0,2]&z(2)=\sigma Gz(0).
 \end{array}
\]
The constraints are on form traces. Extension multiplies both the form and
the squared norm by the same number of copies. Choreography selects
$U_+\oplus U_-$. Within $U_\sigma$, the additional condition
$\Rop z=\eps z$, $\eps=\pm1$, reduces the interval to $[0,1]$ with
\begin{equation}\label{lines}
 Jz(0)=\eps z(0),\qquad Pz(1)=\sigma\eps z(1).
\end{equation}
Indeed $z(2-\tau)=\sigma\eps GJz(\tau)=\sigma\eps Pz(\tau)$.
Conversely these endpoint lines permit continuous extension by reflection,
then translation. Each extension is $H^1$ and obeys both symmetries.

\newpage
\section{From finite matrices to continuum bounds}\label{sec:fem}
To test a physical eigenvalue threshold $\lambda$, change to $\tau=t/s$
and multiply the shifted form by $s$. On any of the intervals above this gives
\[
 B_\lambda(z)=\int\big(|z'|^2-z\T D z\big)\dd\tau,\qquad
 D=s^2(K(s\tau)+\lambda\I).
\]
Here primes denote $\tau$ derivatives. On a mesh of width $1/N$ take
piecewise affine symmetric matrix bounds $D_-\le D\le D_+$ in form order,
and a constant $M$ with $\|D\|\le M$. Set $c_N=9N^2-M>0$.
On the continuous, piecewise affine subspace with the required traces let
$B_{\rm low}$ and $B_{\rm high}$ be the forms replacing $D$ respectively by
$D_++(M^2/c_N)\I$ and $D_-$.

\begin{lemma}\label{lem:count}
For the spectrum $\mu$ of the restricted physical operator,
\[
 n_-(B_{\rm high})\le\#\{\mu<\lambda\}
 \le\#\{\mu\le\lambda\}\le n_{\le0}(B_{\rm low}).
\]
\end{lemma}
\begin{proof}
A negative space for $B_{\rm high}$ is negative for $B_\lambda$.
For the other direction, split $z=v+w$ into its nodal interpolant $v$
and a function $w$ vanishing at every node. The derivative terms are
orthogonal. Cellwise Dirichlet Poincar\'e gives
$\|w'\|^2\ge\pi^2N^2\|w\|^2$. Thus
\[
 B_\lambda(z)\ge
 \int(|v'|^2-v\T D_+v)\dd\tau+c_N\|w\|^2-2M\|v\|\|w\|
 \ \ge\ B_{\rm low}(v).
\]
Any nonpositive subspace for the full form projects injectively onto a
nonpositive space for $B_{\rm low}$, since a nonzero field with zero
interpolant has strictly positive form. The variational characterization
of eigenvalues gives the result.
\end{proof}

\paragraph{Envelopes.}
For each pair let $d=q_i-q_j$, $g=s^2|d|^{-3}$. Its weight is multiplied
by the positive semidefinite form $(z_i-z_j)^2$. With dots denoting
physical time derivatives,
\[
 \ddot g=g\left(15\frac{(d\cdot\dot d)^2}{|d|^4}
              -3\frac{|\dot d|^2+d\cdot\ddot d}{|d|^2}\right).
\]
Shift both endpoint enclosures of $g$ outward by
$(s/N)^2\sup|\ddot g|/8$ using each cell's trajectory tube.
Linear interpolation between lower and upper endpoints separately gives
the desired bounds after adding the enclosed shift $s^2\lambda\I$.
The bound $\sum_{i<j}(z_i-z_j)^2=3|z|^2$ on $E$ and the verified
$3\max g+8s^2<6$ give $M=6$ for $|\lambda|\le8$.
For $8<|\lambda|\le22$ use $M=10$ since $s^2<0.28$.
Reflection at $\tau=1$ reverses the cells and swaps labels $2,3$.
Translation by two time units sends weights in order $(12,13,23)$ to
$(23,12,13)$.

\newpage
\section{The inertia calculations}\label{sec:inertia}
Use $o=(1,-1,0)$ and $e=(1,1,-2)$ as a basis of $E$, with Gram matrix
$M_0=\operatorname{diag}(2,6)$. Given endpoint weights $(u,v,w)$
and a scalar shift $\eta$ including any lower-form correction, the
potential matrix at that endpoint is
\[
 \begin{pmatrix}4u+v+w&3(v-w)\\3(v-w)&9(v+w)\end{pmatrix}+\eta M_0 .
\]
For left and right endpoint matrices $A,B$, integrating the two hat
functions against the affine potential and multiplying the cell form
by $12N$ gives
\[
 \begin{pmatrix}D_{\rm cell}-3A-B&-D_{\rm cell}-A-B\\-D_{\rm cell}-A-B&D_{\rm cell}-A-3B\end{pmatrix},
 \qquad D_{\rm cell}=12N^2M_0 .
\]
Symmetric elimination retains the first node, eliminates successive
interior nodes and substitutes the final trace into the remaining form.
For $U_\sigma$, the trace matrix is
$\tfrac{\sigma}{2}\left(\begin{smallmatrix}-1&3\\-1&-1\end{smallmatrix}\right)$.
For \eqref{lines}, use left coordinate line $(0,1)$ for $\eps=1$ or
$(1,0)$ for $\eps=-1$, and right line $(3,1)$ for $\sigma\eps=1$ or
$(-1,1)$ otherwise. Here both endpoint blocks have size one and ordinary
left-to-right elimination suffices. Every scalar pivot used has an interval
excluding zero. Its sign contributes to the inertia by congruence.

\begin{center}\small
\begin{tabular}{@{}ccll@{}}
\toprule
$\sigma$ & Space & Brackets in increasing order & Count transitions\\
\midrule
$-$ & $W_-$ & 1, 4--5, zero, 11--12, 13--14 & $0,1,3,4,6,8$\\
$+$ & $W_+$ & 2--3, zero, 8, 9--10 & $0,2,3,4,6$\\
\midrule
$\sigma$ & $\Rop$ in $U_\sigma$ & First eigenvalue & Second eigenvalue\\
\midrule
$+$ & $-$ & $0$ & $(13.223,13.229)$\\
$+$ & $+$ & $(1.832,1.834)$ & $(13.328,13.334)$\\
$-$ & $+$ & $(-3.618,-3.616)$ & $(21.767,21.773)$\\
$-$ & $-$ & $0$ & $(21.834,21.841)$\\
\bottomrule
\end{tabular}
\end{center}
\refstepcounter{table}\label{tbl:counts}\noindent\textbf{Table \thetable.}
For each bracket $(a,b)$ in the first two rows, indexed by positions
in Table~\ref{tbl:full}, consecutive entries give an upper count at
$\mu\le a$ and a lower count at $\mu<b$ via Lemma~\ref{lem:count}.
Each zero uses $(-0.002,0.001)$. Final upper counts at $7.99$
are eight and six. In each joint sector, counts at bracket endpoints
run $0,1$ then $1,2$ and both counts at $22$ are two.

\paragraph{Reading the counts.}
Adjacent inequalities force equality throughout the gaps. The two tilts
account for both zero brackets. Removing the real phases leaves conjugate
pairs $e^{\pm\pi i/3}$ in $W_-$ and $e^{\pm2\pi i/3}$ in $W_+$.
Real conjugation pairs equal eigenvalues, and $\Rop$ interchanges the lines
so each pair has both parities. The lowest gap exceeds $0.102$.
Of the two $\Rop$-odd choreographic sectors, the first positive eigenvalue
occurs in $U_+$, giving the asserted sharp constant.

\newpage
\section{Enclosing the shooting root}\label{sec:shooting}
Two integer interval programs use the same exact data \eqref{data}--\eqref{shoot}.
The first encloses the trajectory and its potential for Sections~\ref{sec:fem}--\ref{sec:inertia}.
The second uses different coordinates and derivatives to propagate the normal
response for Section~\ref{sec:iterate}. Each program separately verifies a
contraction on $B$.

\paragraph{Jacobi equations.}
In \texttt{verify.py} set $x=q_1-q_2$, $y=(q_1+q_2)/2-q_3$, so
$q_1=x/2+y/3$, $q_2=-x/2+y/3$, $q_3=-2y/3$. For $d=x,y+x/2,y-x/2$
let $f,g,h$ respectively be $d/|d|^3$. Then
\[
  x''=-2f-g+h,\qquad y''=-3(g+h)/2,\qquad
  (x,y,x',y')(0)=(2p,0,0,3w),
\]
now using physical time. Write $Y=(x,y)$, $V=Y'$ and $F(Y)=Y''$.
With $\delta=s/N$, $I=[0,\sup\delta]$, the step tubes are
\[
  \mathbf Y=Y_0+IV_0+[-0.0015,0.0015]^4,\quad
  \mathbf V=V_0+IF(\mathbf Y).
\]
The checks $Y_0+I\mathbf V\subset\operatorname{int}\mathbf Y$ and
$|d|^2>0.4$ on the tube preclude a first exit, since the acceleration
and hence the velocity stay bounded until then. Advance $Y$ through
degree five and $V$ through degree four at the left endpoint. Bound
both Lagrange remainders using $Y^{(6)}$ on the full tube. The code
differentiates the force four times by the chain rule, with successive
derivatives of $r^{-3/2}$ in $r=d\cdot d$ obtained by multiplication
by $-(2k+1)/(2r)$ at step $k=1,\ldots,4$.

\paragraph{Shooting derivatives.}
Each velocity sensitivity $Z$ at fixed time solves $Z''=DF(Y)Z$,
with zero initial value and initial derivative three times the respective
coordinate vector in the $y$ component. Construct its tube the same way
with padding $0.04$ and $DF(\mathbf Y)$ as coefficient. Enclose
$Z'''=DF(Y)Z'+D^2F(Y)[V,Z]$ throughout the step and use
\[
 Z_1\in Z_0+\delta Z'_0+\tfrac{\delta^2}{2}Z''_0+
          \tfrac{\delta^3}{6}[Z'''],\qquad
 Z'_1\in Z'_0+\delta Z''_0+\tfrac{\delta^2}{2}[Z'''].
\]
The final column of $\Phi'$ is the physical time derivative at the
endpoint. Along the tubes $x\times y$ is positive after the initial
syzygy. If its direct lower bound is nonpositive the code instead
checks a strictly positive derivative and a positive left value, with
the initial exact zero allowed. In particular $a\times d>0$ at the return.

\paragraph{Rounding.}
All endpoints in this solver and in the matrix comparisons are
multiples of $2^{-224}$. Python integers give outward floor and ceiling
quotients. Integer square root on scaled endpoints, adding one unit to
the upper result, encloses the root. A divisor containing zero stops
the calculation.

\newpage
\subsection{Contraction and a separate propagation}
Let $\rho=10^{-8}$ and take an invertible matrix $W$. Write $d$ for the
largest row sum of entrywise absolute upper bounds on $\I-W\Phi'(B)$, and
$e$ for the largest such row sum with $|(W\Phi(c))_i|/\rho$ added
to row $i$. The point residual $\Phi(c)$ is enclosed by a separate
integration. The following rounded upper bounds give $d,e<1$.
\begin{center}
\begin{tabular}{@{}lrrr@{}}
\toprule
System & Cells on $[0,s]$ & $d$ & $e$\\
\midrule
Jacobi &128& $0.027$ & $0.417$\\
Jacobi &167& $0.020$ & $0.134$\\
Cartesian, order 13 &64& $6.75\cdot10^{-6}$ & $4.60\cdot10^{-5}$\\
Cartesian, order 12 &80& $6.73\cdot10^{-6}$ & $5.05\cdot10^{-5}$\\
\bottomrule
\end{tabular}
\end{center}
Hence $\xi\mapsto\xi-W\Phi(\xi)$ maps $B$ into its interior and
contracts there. Its unique fixed point gives the required zero.
The Jacobi solver takes $W$ to be the exact rational inverse of the
midpoint of the Jacobian enclosure and rounds its entries outwards.
The Cartesian solver uses
\[
 W=10^{-6}\begin{pmatrix}
 146520&571850&-43935\\-240542&-139437&315005\\262677&-404906&38069
 \end{pmatrix}.
\]
Invertibility also follows from $d<1$ since $W\Phi'(c)$ is then invertible.

\paragraph{Cartesian propagation.}
In \texttt{certify.cpp} the state consists of the two position columns
of $X$, four derivative columns with respect to $u,v$, four normal
solutions specified below and all ten velocities. For this system
$Y''=F(Y)$ use the same tube argument with position padding $0.01$,
velocity padding $10^{-7}$ and both strict inclusions. The initial parameter derivatives in the two
physical axes have zero positions and velocities $(e,0)$ and $(0,e)$.
Taylor coefficients are in the step fraction. For a pair difference
$d=q_j-q_i$, $r=d\cdot d$ and $g=r^{-3/2}$, convolution in
$2rg'=-3r'g$ gives
\[
 g_n=-\frac{\sum_{j=1}^n(2n+j)r_jg_{n-j}}{2nr_0}.
\]
Sensitivities use $r\,\Delta g=-3g\,\Delta r/2$, $\Delta r=2d\cdot\Delta d$.
The force contributions are $gd$, $g\Delta d+d\Delta g$ and $g(z_j-z_i)$.
Integrate with $Y_{n+1}=\delta V_n/(n+1)$, $V_{n+1}=\delta F_n/(n+1)$.
For order $k$, sum terms through $k-1$ from the left state and add
coefficient $k$ computed afresh on the full tube. Autonomy makes this
last interval a bound on the Taylor remainder at unit step fraction.
Endpoints are signed 64-bit multiples of $2^{-54}$, with checked narrowing,
signed 128-bit products, outward quotient rounding and integer root brackets.

\newpage
\section{Counting every traversal}\label{sec:iterate}
The Cartesian propagation gives $r_{ij}^2>0.445$ throughout. It also checks
$q_1\cdot\dot q_1>0$ up to the last two cells on both grids and strict decrease on those
two. The return is therefore the first radial zero. After rotating and
scaling $p$ to $(1,0)$, Newtonian scaling gives initial velocity
$|p|^{-1/2}(p_xu+p_yv,p_xv-p_yu)$. The program places this within
$10^{-6}$ in sup norm of $(0.347116768716,0.532724944657)$.
Since $a\perp d$ gives equal distances from $q_1$ and $\dot d\parallel a$,
this is the section and local uniqueness box in Kapela and
Zgliczy\'nski \cite[Lemma 3.5]{kz}. The proof above identifies the orbit
by its own box and does not use a numerical orbit from the literature.

\subsection{The endpoint correction}
Take time zero for this paragraph at a noncollinear point and let
$\ell=mT$. Work in an orthonormal basis of $E$. Zero angular momentum
gives $X\T X'=(X')\T X$, so $C=X'(0)P_0^{-1}$ is symmetric for
$P_0=X(0)$. Let $B_0''=-KB_0$ with $B_0(0)=0$, $B_0'(0)=\I$ and put
$D_\ell=P_0^{-1}B_0(\ell)P_0\IT$. We show that when $D_\ell$ is invertible,
\begin{equation}\label{periodic}
 \ind Q_{[0,\ell]}^{\rm per}=6m-n_-(D_\ell),\qquad
 \nul Q_{[0,\ell]}^{\rm per}=2 .
\end{equation}

Add $z(0)\T C z(0)-z(\ell)\T C z(\ell)$ to the form on unrestricted
traces, obtaining $\widetilde Q$. This leaves periodic traces unchanged
and annihilates each $Xa$ against all fields by integration by parts.
Every field decomposes uniquely as $v+Xa$ with $v(\ell)=0$.

On $v(\ell)=0$, the modified form has index $6m$ and is nondegenerate.
Indeed, for a moving right endpoint $h$ the natural left condition is
$v'(0)=Cv(0)$. Its zero-energy solutions are exactly $Xa$.
Right Dirichlet kernels occur precisely at syzygies and have dimension
one because $X$ has rank one there. For small $h$ the positive
derivative term dominates by the endpoint Poincar\'e and trace bounds.
At a crossing let $y=Xa$ vanish at $h$. On the fixed interval $[0,1]$,
the form is
\[
 h^{-1}\int_0^1 |v'|^2\dd r-h\int_0^1 v\T K(hr)v\dd r+v(0)\T C v(0).
\]
Evaluated on $y(h\,\cdot)$ with free right trace, this equals
$y(h)\T y'(h)$. At the crossing its total derivative is $|y'(h)|^2$.
The two field derivative terms each give $|y'(h)|^2$ by the endpoint
pairing. The partial form derivative is $-|y'(h)|^2<0$ by uniqueness.
Each simple eigenvalue thus crosses downward, giving the count
by separated focal theory \cite{howard}. The last endpoint is regular.

\newpage
Periodicity imposes only the additional trace $P_0^{-1}v(0)=0$.
Its two representatives on $v(\ell)=0$ are the columns of
\[
 w=(XP_0^{-1}B_0(\ell)-B_0)P_0\IT .
\]
Indeed $\widetilde Q(wb,v)=b\T P_0^{-1}v(0)$ by integration by parts,
and $P_0^{-1}w(0)=D_\ell$. Thus $D_\ell$ is their symmetric Gram
matrix. When invertible, this plane splits off orthogonally and
the constrained space is its complement \cite{tran}. Restoring the two
free tilt directions proves \eqref{periodic}.

\subsection{Evaluating the correction from one twelfth}
Use the original time in \eqref{sym} and take the starting section at $-s$,
so $P_0=X(-s)$. The transition $F$ of the normal equation from $0$ to $s$
has top row $(U,V)$ and is symplectic. Time reversal gives the transition
from $-s$ to $s$ as $F\mathcal J F^{-1}\mathcal J$ with
$\mathcal J=\operatorname{diag}(J,-J)$. Its upper-right block is
$B_*=(UJV\T+VJU\T)J$.

In the symplectic coordinates
$(z,z')=(P_0a,CP_0a+P_0\IT b)$, the step with the permutation $G$ undone
has first block column $\binom{R}{0}$ by \eqref{sym}. Symplecticity gives
the second block column $\binom{RH}{R}$ with
\[
 H=X(s)^{-1}B_*P_0\IT
   =-X(s)^{-1}(UJV\T+VJU\T)X(s)\IT .
\]
Indeed $X(s)=GP_0R$ and $P_0=-JX(s)$. By covariance the same matrix
acts at each step in the relabelled frame. Six steps restore the labels.
The upper-right block is $\sum_{j=0}^5R^{-j}HR^j$, diagonal in the
reflection basis with entries $6h_\pm$, where $h_\pm$ are the diagonal
entries of $H$ on the $\pm1$ lines. The full-period transition thus has
identity diagonal blocks, zero lower-left block and upper-right block
$D_T$. Consequently $D_{mT}=mD_T$.

Take $\ell_+=(0,1,-1)$, $\ell_-=(2,-1,-1)$. Their images under $X(s)\T$
are $d$ and $3a$, respectively in the $+$ and $-$ lines of $R$.
Using $J=-oo\T/2+ee\T/6$ on $E$ gives
\[
 6h_\pm=\frac{6(\ell_\pm\T Uo)(\ell_\pm\T Vo)
                -2(\ell_\pm\T Ue)(\ell_\pm\T Ve)}
                   {|X(s)\T\ell_\pm|^2}.
\]
The four normal solutions use initial positions $o,e,0,0$ and velocities
$0,0,o,e$. Both Cartesian grids certify
\[
  -4.464182<6h_+<-4.464176,\qquad 1.656417<6h_-<1.656419 .
\]
This gives one negative shear for every positive iterate and finishes
Theorem~\ref{th:main}. The calculation refines the vertical Jordan-block
description in \cite[Sections 4.3--4.4]{cfm} by enclosing both signs in
the specified coordinates.

\newpage
\section{A saddle in a rotating choreography space}\label{sec:rot}
We use the class in \cite[eqs.~(1.3)--(1.5)]{sakaguchi} with three
bodies and frame parameter $3/2$. Rescale the inertial period to $4\pi$,
writing $\alpha=4\pi/T$ and $\widehat q(t)=\alpha^{2/3} q(t/\alpha)$.
Choose physical axes $X,Z$ in the plane along $a$ and its positive
quarter-turn. In coordinates $(X,Y,Z)$ the planar reflection $R$
is the restriction of $D_0=\operatorname{diag}(-1,-1,1)$, a half-turn
about $Z$. Here $X$ denotes an axis, distinct from the earlier matrix $X(t)$. With $U(t)$ the rotation about $Z$ by angle $3t/2$,
set $q_{\rm rot}(t)=U(t)\widehat q(t)$. Since
$U(t+2\pi/3)=U(t)D_0$ and
$\widehat q(t+2\pi/3)=GD_0\widehat q(t)$, this is a $2\pi$-periodic
rotating choreography. Its centre of mass vanishes identically.
Writing $A_Z$ for infinitesimal axial rotation, the covariant kinetic
derivative $(\partial_t-\tfrac32 A_Z)(U(t)w(t))$ equals $U(t)\dot w(t)$, and the potential is rotation invariant.
Consequently this is a critical point of the rotating action.

\begin{theorem}[Computer-assisted]\label{rotating}
On the full spatial choreography space in the rotating frame,
$q_{\rm rot}$ has index one and nullity two. The kernel consists of
time translation and axial rotation.
\end{theorem}
\begin{proof}
A tangent field in this class pulls back bijectively to a centre-free
inertial field satisfying, in the original scale,
\[
            w(t+2s)=GD_0w(t).
\]
Indeed a shift of $2\pi/3$ in the rotating variables corresponds to
$2s$, and three such shifts give the half-period twist $D_0$.
The rotation, change of scale and reduction to a single body's
generating loop preserve inertia and nullity. More explicitly, taking
$\alpha^{2/3}U(t)w(t/\alpha)$ and using the single-body normalization
in \cite[(1.4)]{sakaguchi} multiplies the full-period inertial quadratic
form by $\alpha^{1/3}/6$. The factor $1/6$ accounts for three labels
and half the inertial period. The Hessian splits orthogonally into the
inertial $Y$ direction and the $X,Z$ plane by reflection across that
plane. The former space is exactly $U_-$ and has index one and nullity
one by Table~\ref{tbl:counts}.

\paragraph{The planar block.}
In the original time units consider $w(t+2s)=GRw(t)$ in the plane.
Split by $\Rop$ with action $w(t)\mapsto Jw(-t)$ and sign $\eps$.
Restriction to $0\le\tau\le1$ gives the traces
$Jw(0)=\eps w(0)$ and $PRw(1)=\eps w(1)$ as in \eqref{lines}.
The shift test at $\lambda=2$ uses the following pair matrices in
the role of the unshifted part of $D$ in Lemma~\ref{lem:count}.
For a planar difference $d=q_i-q_j$, $r=d^Td$ and $g=s^2/r^{3/2}$,
the matrix acting on $w_i-w_j$ is
\[
              H_d=g(\I-3dd^T/r).
\]
The sign follows by taking the negative Hessian of $1/|d|$.
Each matrix has norm $2g$. The centre-free identity for differences
and the verified bound $6\max g+2s^2<8$ therefore allow $M=8$.
For each cell take the interval enclosure of $H_d$ over its position
tube, in the fixed basis $a/|a|$ and its quarter-turn, enclosing $a$
at the shooting endpoint. Round each entry midpoint down to the
dyadic grid and add to the diagonal the maximum absolute row sum bound
for the error. This bounds $H_d$ from above in form order because the
error is symmetric. Pull back these upper matrices along the three
difference maps, sum and include the scalar shift $2s^2+64/(9N^2-8)$
rounded upwards.

\newpage
In coordinates $(o_X,o_Z,e_X,e_Z)$ the mass matrix is
$M_0=\operatorname{diag}(2,2,6,6)$. Writing $A$ for the resulting
constant cell potential form in these coordinates, the two diagonal
blocks are $12N^2 M_0-4A$ and the off-diagonal block is
$-12N^2 M_0-2A$, with the same scaling as before.
Restrict both endpoint blocks to their two trace lines, one for each
coordinate. At the left both use the $J$ line of sign $\eps$, at
the right the $P$ lines of signs $-\eps,+\eps$ respectively.
The script \texttt{plane.py} performs symmetric elimination in order,
starting with two coordinates, then four for each interior node and
finally two. All pivots exclude zero. Both grids give upper counts at
$2$ of one for $\eps=+1$ and zero for $\eps=-1$.
Time translation gives the exact null field $\dot q$ in the first
space. Thus the planar block has index zero and nullity one, with all
remaining eigenvalues above $2$ in the original normalization.

The rotating choreography therefore has index one and nullity two.
The kernel consists of infinitesimal time shift and axial rotation,
since the inertial time shift maps to the rotating time shift minus
$3/2$ times the axial rotation, and the normal tilt in $U_-$ maps to
that rotation. \end{proof}
The index establishes a local saddle. Whether this critical point
realizes the global mountain-pass level discussed in \cite{sakaguchi}
remains a separate question.

\section{The unrestricted spatial index}\label{sec:fullplanar}
\begin{theorem}[Computer-assisted]\label{th:spatial}
For the orbit of Theorem~\ref{th:main} the full spatial Hessian on
centre-free $T$-periodic fields has index seven. Its restriction to
choreographic fields has index one. Both kernels are the four-dimensional
space generated by infinitesimal spatial rotations and time shifts.
\end{theorem}

\begin{proof}
We retain the axes, notation and centre constraint of
Section~\ref{sec:rot}, but allow arbitrary $T$-periodic planar fields.
Use the order-six symmetry
$\mathcal A w(t)=RG^{-1}w(t+2s)$.
Covariance of the pair Hessians under the isometries \eqref{sym} gives
invariance under $\mathcal A$ and $\Rop$, with
$\Rop\mathcal A\Rop=\mathcal A^{-1}$.
The commuting involutions $\mathcal A^3w(t)=Rw(t+6s)$ and $\Rop$
have signs $(\sigma,\eps)$. Each joint problem reduces to $0\le\tau\le3$
and the traces
\[
       Jw(0)=\eps w(0),\qquad RJw(3)=\sigma\eps w(3),
\]
by reflection and half-period extension. For the real phases of
$\mathcal A$ itself the interval ends at $1$ and the second condition
is $RPw(1)=\sigma\eps w(1)$, now with $\sigma$ the phase.

\paragraph{Resolving a small positive pair.}
The constant cell envelopes are replaced by linear ones as in
Section~\ref{sec:fem}. For $|\lambda|\le1$ we check
$6\max g+s^2<6$ and use $M=6$. Write $k=3g/r$ so
$H_d=g\I-kdd^T$. Put $u=(d\cdot\dot d)/r$ and
$v=(|\dot d|^2+d\cdot\ddot d)/r$. In physical time,
\[
 \ddot g=(15u^2-3v)g,\quad
 \dot k=-5uk,\quad\ddot k=(35u^2-5v)k.
\]
For each entry of $H_d$ apply the linear interpolation error bound
with second derivative
$\ddot g\I-\ddot kB-2\dot k\dot B-k\ddot B$, where $B=dd^T$,
evaluated over the whole cell. Enlarge both endpoint intervals by
this error. Round their midpoints and add or subtract the row-sum
allowance of Section~\ref{sec:rot}, giving upper and lower bounds
for the entire linear interpolant in form order. On the second unit
of $\tau$, reverse time, exchange labels $2,3$ and conjugate by $L$.
On the third unit apply $G$ to the first unit and conjugate by $R$.
Use the block formula of Section~\ref{sec:inertia} with the planar
mass matrix, elimination and traces above.

\newpage
The script \texttt{total.py} verifies the following bounds on both grids.
An upper row bounds the count at or below $\lambda$ and a lower row
the count strictly below $\lambda$. Columns are ordered by
$(\sigma,\eps)$.
\begin{center}\small
\begin{tabular}{@{}lrrrrr@{}}
\toprule
Space and bound & $\lambda$ & $++$ & $+-$ & $-+$ & $--$\\
\midrule
$\mathcal A^3$ upper & $-0.08$ & 0 & 0 & 0 & 0\\
$\mathcal A^3$ lower & $-0.07$ & 0 & 0 & 1 & 1\\
$\mathcal A^3$ upper & $0.0005$ & 1 & 0 & 1 & 2\\
$\mathcal A^3$ lower & $0.0025$ & 2 & 1 & 1 & 2\\
$\mathcal A^3$ upper & $0.9$ & 2 & 1 & 1 & 2\\
$\mathcal A$ real phases upper & $0.9$ & 1 & 0 & 0 & 1\\
\bottomrule
\end{tabular}
\end{center}
Time shift supplies a zero mode in $++$ and planar infinitesimal
rotation supplies one in $--$, since a quarter-turn anticommutes
with $R$. These exhaust both real phases below $0.9$. The other modes
must occur in conjugate pairs. Hence the planar operator through $0.9$
has one double eigenvalue in $(-0.08,-0.07)$, two exact zero modes and
one double eigenvalue in $(0.0005,0.0025)$. Both doublets break
choreography, whose planar constraint is $\mathcal A^2w=w$.
Adding the vertical counts gives spatial index seven and nullity
four, or index one and nullity four with choreography. In either
case the kernel is generated by time translation and spatial rotations.
\end{proof}
\section{Local persistence under a small rotation}\label{sec:branch}
Liang, Xia and Zhou \cite[Section 5.1]{lxz} use the planar class $H'$
with choreography and the product of two reversals. Their strict
local minimality assumption uses numerical information from \cite{decomp}.
The $D_6$ result in \cite[Section 8]{stav} concerns one sector.
The last row of the planar calculation tests both sectors directly.

\begin{theorem}\label{th:branch}
In the planar $H'$ class the orbit of \eqref{data}--\eqref{shoot}
is a strict $H^1$ local minimizer. For sufficiently small real
$\beta$ there is a locally unique real analytic branch of critical
profiles $x_\beta$ in that class through $q$. Each profile is a strict
local minimizer in the class for the action with frame term $\beta/T$.
The corresponding inertial solutions return after $T$ up to rotation
through $\beta$.
\end{theorem}

\begin{proof}
Use axes along $a$ and its quarter-turn, with the order of labels
$(q_3,q_2,q_1)$ when comparing to \cite{lxz}. With their inverse time
and inverse permutation conventions, conjugating back gives
$S_C=\mathcal A^2$ (shift $T/3$ and label action $G$),
$S_T=\Rop$ and $S_M=\mathcal A^3$.
Indeed the transposition $(13)$ sends $(23)$ to $J$ and reverses the
three-cycle. The fixed space of $\langle S_C,-S_TS_M\rangle$ thus has
$\mathcal A^2w=w$ and $\Rop\mathcal A^3w=-w$. Its two
$(\mathcal A,\Rop)$ signs are $(+,-)$ and $(-,+)$. Both have zero as
upper count at $0.9$. Hence the planar second variation $Q_p$ satisfies
$Q_p(w)\ge0.9\|w\|_{L^2}^2$ there. Since the potential is bounded,
$\|w'\|_{L^2}^2\le Q_p(w)+c\|w\|_{L^2}^2$ for a finite constant $c$.
This gives coercivity in $H^1$.

For a sharper check, \texttt{fixed.py} bounds the first eigenvalues
in these two sectors by $(2.291,2.297)$ and $(1.905,1.911)$, respectively.
The same tests on $[0,1]$ use $M=7$ up to $\lambda=3$ since $6+2s^2<7$.
Each left endpoint gives upper count zero, each right endpoint lower
count one, and $3$ gives upper count one in each sector. Both are simple.

\newpage
Write $J_2$ for positive quarter-turn in the plane. On periodic
profiles define
\[
  A_\beta(x)=\int_0^T
   \left(\tfrac12\sum_i|\dot x_i+(\beta/T)J_2 x_i|^2
      +\sum_{i<j}|x_i-x_j|^{-1}\right)\dd t .
\]
This action is real analytic in a neighbourhood of $(0,q)$.
Indeed $H^1$ embeds into $C^0$, and separation gives a uniformly
convergent binomial series in the relative squared-distance increments
for small increments in $H^1$. The kinetic term is polynomial.
On the fixed subspace the derivative in $x$ of the stationarity map
$(\beta,x)\mapsto D_x A_\beta$ at $(0,q)$ is an isomorphism to its
dual by coercivity and Lax--Milgram. The analytic implicit function
theorem gives the local branch and its uniqueness there. Coercivity
persists by continuity in the operator norm. Taylor expansion gives
strict local minimality at every point of the branch.

The generating shift preserves orientation in both time and space.
The other generator reverses both, so its physical reflection
anticommutes with $J_2$. Thus $A_\beta$ is invariant under the finite
group. At a fixed profile its derivative on any variation equals its
derivative on the group average, which vanishes. The Euler--Lagrange
equation and periodic covariant velocity follow, with smoothness from
the collision-free equation. Therefore
$y_\beta(t)=\exp((\beta t/T)J_2)x_\beta(t)$ is a Newtonian solution
with both position and velocity rotated through $\beta$ after $T$.
\end{proof}

\paragraph{How the choice of space changes the result.}
Every row below describes the same orbit at the specified base
frequency. In the first four rows the inertial period is $T$.
The last row uses the rescaling in Section~\ref{sec:rot}.
\begin{center}\small
\begin{tabular}{@{}lrrl@{}}
\toprule
Variations & Index & Nullity & Source\\
\midrule
Spatial, periodic & 7 & 4 & Theorem~\ref{th:spatial}\\
Spatial, choreographic & 1 & 4 & Theorem~\ref{th:spatial}\\
Planar, choreographic & 0 & 2 & Section~\ref{sec:fullplanar}\\
Planar, $H'$ & 0 & 0 & Theorem~\ref{th:branch}\\
Rotating, choreographic at $3/2$ & 1 & 2 & Theorem~\ref{rotating}\\
\bottomrule
\end{tabular}
\end{center}
The two zero modes lost on passing to $H'$ are precisely the planar
rotation and the time shift. In three dimensions the extra zero modes
come from tilting the orbital plane. A frame rotation can split these
modes, so an index count at zero frame angle alone does not determine
the number of negative directions on a nearby family.

\newpage
\section{Three responses to rotation}\label{sec:response}
Chenciner, F\'ejoz and Montgomery~\cite[Theorem 1 and the ensuing
uniqueness discussion]{cfm} describe three families and numerical
nondegeneracy tests. Wulff and Schebesch~\cite{ws} study numerical
continuation. Calleja et al.~\cite{calleja} prove that Marchal's $P_{12}$
family connects the Lagrange triangle to the figure-eight. Here we
distinguish the three local branches by the derivative of angular
momentum with respect to the frame angle.

Return to the original orbit $q$ of period $T=12s$ in
\eqref{data}--\eqref{shoot}. Write $e_1=a/|a|$, let $e_2$ be its positive
quarter-turn in the plane and set $e_3=e_1\times e_2$. In the right-handed
coordinates of Section~\ref{sec:rot}, $(e_1,e_2,e_3)=(X,Z,-Y)$.
The parameter $b\in\R^3$ is the angle vector per period.
Put $B_bu=b\times u$. On spatial
$H^1$ loops with zero centre of mass, consider
\[
 A_b(x)=\int_0^T\left(\tfrac12\sum_j|\dot x_j+T^{-1}B_bx_j|^2
       +\sum_{j<k}|x_j-x_k|^{-1}\right)\dd t .
\]
An inertial orbit is $y(t)=\exp(tB_b/T)x(t)$. A choreography in frame
coordinates obeys $x(t+T/3)=G^2x(t)$, where $Gx=(x_2,x_3,x_1)$.

\begin{theorem}[Computer-assisted]\label{th:response}
In the slice of Section~\ref{slice} each axis $b=\beta e_i$ gives a locally
unique analytic branch of critical choreographies through $q$. Every
nearby full critical profile in this slice with small nonzero $b$ lies on
one of these branches. Define $\chi_i$ by
$\sum_j y_j\times\dot y_j=(\chi_i\beta+O(\beta^3))e_i$.
Table~\ref{tbl:response} encloses the slopes in open intervals and
gives the indices for sufficiently small $\beta\ne0$.
\end{theorem}
\refstepcounter{table}\label{tbl:response}\begin{center}\small
\begin{tabular}{@{}llrrr@{}}
\toprule
Axis & $\chi_i$ & Index change & Full index & Choreography\\
\midrule
$e_1$ & $(-0.22400537,-0.22400536)$ & $0$ & $7$ & $1$\\
$e_3$ & $(-0.06136346,-0.06136345)$ & $+1$ & $8$ & $2$\\
$e_2$ & $(\phantom{-}0.60371242,\phantom{-}0.60371243)$ & $+2$ & $9$ & $3$\\
\bottomrule
\end{tabular}
\end{center}
\noindent\textbf{Table \thetable.} The indices refer to all centre-free
periodic variations and to those satisfying choreography, respectively.
The change relative to $b=0$ is the same in both spaces. Nullity is two
in both. The absolute counts use Theorem~\ref{th:spatial}.

\paragraph{Strategy.}
First eliminate all but the symmetry directions. The reduced action is
even in each coordinate of $b$, and its second derivatives determine the
two modes that leave zero. A boundary system on one twelfth of the orbit
encloses these derivatives. A separate calculation with the full return
map checks the kernel and the slopes using the same short transition.
The analysis is local and gives no bound on the size of the neighbourhood
or on linear stability.

\newpage
\subsection{A slice with three reflection symmetries}\label{slice}
With $J,P$ as before, extend $R$ to $I-2e_1e_1\T$ on physical space.
It fixes $e_3$, whereas the half-turn $D_0$ sends $e_3$ to $-e_3$.
The orbit satisfies
\[
 q(t+2s)=GRq(t),\qquad q(-t)=-Jq(t),\qquad q(s-t)=-PRq(s+t).
\]
The tangent space $\mathcal Z$ to time shifts and rotations at $q$ has basis
$\dot q,g_1,g_2,g_3$, where $g_i=B_{e_i}q$. Rotations are independent
at $s$. At $0$ the velocity field is even under $J$ and nonzero,
whereas all three rotation fields are odd there.
Section~\ref{return} verifies that $\mathcal Z$ is exactly the periodic kernel.
Write $S$ for the $L^2$ orthogonal complement of $\mathcal Z$ in the form domain.

On the affine slice $q+S$, stationarity has a unique analytic solution
$x(b)$ near $q$. Indeed the collision-free action is analytic by
$H^1\hookrightarrow C^0$ and the locally convergent power series for each
inverse distance. On $H^1$ its Hessian at $(0,q)$ differs from the Riesz
map by a compact operator by the compact inclusion into $L^2$. The
restriction to $S$ is invertible by the kernel assertion and symmetry.
The analytic implicit function theorem applies. Uniqueness under the
labelled $T/3$ shift gives choreography for all $x(b)$.
The residual force is an $L^2$ linear combination of the smooth fields
in $\mathcal Z$, so the profile equation gives smoothness by bootstrapping.

Write $F(b)=A_b(x(b))$. For an orthogonal spatial map $D$, a label
permutation and a time isometry of sign $\eta$, the transformed angle is
$\eta\det(D)Db$ by the cross product rule. Each operation fixing $q$
preserves the slice. The following three induced maps preserve $F$.
\begin{center}\small
\begin{tabular}{@{}lc@{}}
\toprule
Operation on a profile & Signs on $(b_1,b_2,b_3)$\\
\midrule
Reflection across the orbital plane & $(-,-,+)$\\
$\A x(t)=RG^{-1}x(t+2s)$ & $(+,-,-)$\\
$x(t)\mapsto-Jx(-t)$ & $(-,-,-)$\\
\bottomrule
\end{tabular}
\end{center}
These signs generate independent sign changes. Thus $F$ is even in
each coordinate. Its first partials have the form
$\partial_i F=b_i(\chi_i+O(|b|^2))$ for $\chi_i=\partial_i^2 F(0)$.

The remaining criticality equation is $b\times\nabla F=0$.
Indeed $A_b(Ux)=A_{U^{-1}b}(x)$ for proper rotations $U$ and
$\nabla F=\partial_b A_b(x(b))$ by slice stationarity. Time shifts
always give zero first derivative. Together with $S$ these four
directions span the whole tangent space near $q$. If the $\chi_i$
are distinct, two nonzero components of a sufficiently small $b$
would force unequal quotients $\partial_iF/b_i$ to agree. Each
coordinate axis solves the equation by evenness.

\newpage
\subsection{Index splitting and angular momentum}
Any sufficiently close profile can be put in the slice by a time
shift and a small rotation, rotating $b$ along with it. For the
finite-dimensional implicit equations of orthogonality the derivative
at $q$ is a Gram matrix of $\mathcal Z$ up to signs. Smoothness of those
equations in the time shift follows by shifting the smooth test
functions. The classification is in body coordinates, with signed
axis parameters. It does not count label or time choices as separate
families.

At $b=\beta e_i$ consider the lifted surface
\[
 U\longmapsto Ux(U^{-1}b), \qquad U\in SO(3).
\]
Its action is $F(U^{-1}b)$. Together with the time direction, its
tangent at the identity complements $S$, by continuity from $\beta=0$.
The mixed Hessian between that tangent and $S$ vanishes. To see this,
differentiate stationarity against $Uw$, $w\in S$, along the surface.
The derivative of the test vector is multiplied by a vanishing full
first variation. The time direction lies in the kernel.
On $S$ the index stays fixed by invertibility and continuity.
The same reasoning applies to the choreography subspace since it
contains $\mathcal Z$, is invariant under physical rotations and is the fixed
space of a finite unitary symmetry commuting with the base Hessian.

A unit-speed rotation tilting axis $i$ towards $j$ contributes the
second derivative
\[
 \beta^2\partial_j^2 F(\beta e_i)-\beta \partial_i F(\beta e_i)
     =\beta^2(\chi_j-\chi_i)+O(\beta^4).
\]
The two tilt directions are orthogonal for the Hessian by sign symmetry.
Thus each smaller slope contributes one negative direction. Axial rotation
and time translation give exactly two zero directions. Ordering the
slopes as $\chi_1<\chi_3<\chi_2$ gives Table~\ref{tbl:response}.

\paragraph{Meaning of the slopes.}
At a full critical point the inertial angular momentum $L$ is constant.
Its expression in the moving frame is $T$-periodic, so $L$ is fixed by
$\exp(B_b)$. For $0<|b|<2\pi$ this makes $L$ parallel to $b$. Therefore
\[
 \nabla F(b)=\frac1T\int_0^T\sum_j x_j\times
       (\dot x_j+T^{-1}B_bx_j)\dd t=L
\]
on the three branches. At $b=0$ the symmetric initial conditions give
$L=0$. Evenness now gives the claimed odd expansions. In particular
each signed axial momentum also serves as a local parameter.
At fixed small $|\beta|>0$ the critical values satisfy
\[
 F(\beta e_1)< F(\beta e_3)<F(0)<F(\beta e_2),
\]
since $F(\beta e_i)=F(0)+\chi_i\beta^2/2+O(\beta^4)$.

\paragraph{Identification of the planar branch.}
The $H'$ branch of Theorem~\ref{th:branch} equals $x(\beta e_3)$.
Indeed $H'$ is orthogonal to the two vertical rotation fields.
On the planar kernel, time translation and infinitesimal rotation
have $\Rop\A^3$ sign $+$, while $H'$ has sign $-$. Thus the branch
lies in $q+S$. It is fully critical by planar reflection and the argument
of Theorem~\ref{th:branch}, so slice uniqueness applies.

\newpage
\subsection{A boundary calculation on one twelfth of the orbit}\label{sec:response-boundary}
Let $V_i=\partial_i x(0)$ and let
$Y_i=V_i+(t/T)g_i$ be the derivative of the inertial solution.
Then $Y_i$ solves the homogeneous Newtonian variational equation.
For $\sigma=(1,-1,-1)$ the symmetries of Section~\ref{slice} give
\[
 J V_i(-t)=V_i(t),\qquad \A V_i=\sigma_i V_i .
\]
Reflection in the orbital plane makes $V_1,V_2$ vertical and $V_3$
planar. At $0$ the initial data necessarily have the form
\[
 Y_i(0)=e\,u,\quad \dot Y_i(0)=o\,v,\qquad
 e=(1,1,-2),\quad o=(1,-1,0).
\]
Here $u,v$ are physical vectors, each with only its allowed components.
Indeed $g_i(0)$ is odd in the labels. At $s$ the reversal and shift yield
$PRV_i(s)=\sigma_i V_i(s)$ and
$PR\dot V_i(s)=-\sigma_i\dot V_i(s)$.
On the other hand $PRg_i(s)=-\sigma_i g_i(s)$ and
$PR\dot g_i(s)=\sigma_i\dot g_i(s)$. Consequently, with
$\Pi_\delta=(I+\delta PR)/2$,
\begin{equation}\label{boundary}
 \Pi_{-\sigma_i}Y_i(s)=g_i(s)/12,\qquad
 \Pi_{\sigma_i}\dot Y_i(s)=\dot g_i(s)/12 .
\end{equation}
The derivative term $g_i(s)/T$ has zero projection in the second
equation. This is a linear system of order two for each in-plane axis
and order four for the normal axis.

For clarity put $o'=(0,1,-1)$, $e'=(2,-1,-1)$ and $a^\perp=e_3\times a$.
For axis one the scalar test vectors on position and velocity are
$o',e'$ respectively. For axis two they are $e',o'$. For axis three
test position against $o'a,e'a^\perp$ and velocity against
$e'a,o'a^\perp$. These span exactly the indicated projection ranges
because $P$ has signs $-,+$ on $o',e'$ and $R$ has signs $-,+$ on
$a,a^\perp$. No normalization enters the tested equations.

Write $q(0)=op$, $\dot q(0)=ew$. Differentiating $L$ at this instant yields
\begin{equation}\label{response}
 \chi_i=2(e_i\times p)\cdot v-6(e_i\times w)\cdot u .
\end{equation}
For an unnormalized axis $d$ the program uses $d$ on both sides
of the response calculation, first in $g_i$ and then in
\eqref{response}. Dividing the final scalar by $|d|^2$ restores the
unit-axis value. This avoids square roots of axis lengths during
the short solve. The code checks every pivot and both endpoints of
each bracket in Table~\ref{tbl:response}.

\paragraph{Sign check from the two vertical shears.}
In the normal equation let $X$ have rows $q_j\T$ in the orbital plane.
At a nonsingular section the two tilt solutions give symplectic
coordinates $(a_0,b_0)$ by writing the initial field and velocity as
$(Xa_0,\dot Xa_0+X^{-\mathsf T}b_0)$ in an orthonormal centre basis.
Zero angular momentum gives $X\T\dot X=\dot X\T X$. The one-period shear
of Section~\ref{sec:iterate} therefore sends $a_0$ to $a_0+D_T b_0$
while fixing $b_0$. The inertial derivatives must change by $g_i$ in
one period. The normal components of $g_1,g_2$ are $Xe_2,-Xe_1$,
respectively. Hence $D_T b_0=e_2$ or $-e_1$ in planar coordinates.
The symplectic pairing with the tilt gives $\chi_1=1/D_+$ and
$\chi_2=1/D_-$, where $D_\pm=6h_\pm$ act on the $e_2,e_1$ lines in that
order. The interval products with the independently solved slopes
both contain one.

\newpage
\subsection{The full return map}\label{return}
Write $\mathcal F$ for the linearized transition from $0$ to $s$ in
centre-free phase space. For any orthogonal label and spatial map
$U$ denote the reversing lift by $[U]=\operatorname{diag}(U,-U)$.
Reflection at $s$ gives the transition from $0$ to $2s$ as
$[PR]\mathcal F^{-1}[PR]\mathcal F$. The two minus signs from the
physical reflection $-PR$ cancel. Undoing $GR$ gives
\[
 D=[J]\mathcal F^{-1}[PR]\mathcal F,\qquad \M=D^6.
\]
Indeed $(GR)^{-1}PR=J$ and six repetitions restore labels and axes.
The script \texttt{returnmap.py} computes $\mathcal F^{-1}$ by symplectic
transpose in the mass metric and checks the product contains identity.
It encloses a rank-eight minor of $\M-I$ by complete pivoting. All
eight pivot magnitudes exceed $0.016$. The four exact tangent fields
of Section~\ref{slice} give the opposite bound on rank by uniqueness
of the initial-value problem. Thus $\ker(\M-I)$ has dimension four.
This also proves the kernel
assertion needed in Section~\ref{slice}.

\paragraph{A second response calculation.}
Use $\Omega((u,v),(r,s'))=\pair{u}{s'}-\pair{v}{r}$ with the mass metric.
Use $G_1,G_2,G_3,G_4$ for the initial phase data of $g_1,g_2,g_3,\dot q$.
These vectors span an isotropic space $K$. Pairings of rotations vanish
by zero angular momentum and the energy is rotation invariant.
Symplecticity and rank imply
$\operatorname{im}(\M-I)=K^\Omega$. Thus
\[
              (\M-I)W_i=G_i
\]
is consistent for each $i$. The program sets the four free coordinates
to zero and solves the certified minor. Each pairing
$\Omega(G_j,W_i)$ is independent of this choice since $K$ is isotropic.

For $i\le3$ the phase data of $Y_i$ solve this same system by periodicity
of $V_i$. Hence the first three diagonal pairings give the three slopes.
For $i=4$ the derivative of the family
$\lambda^{-2/3}q(\lambda t)$ at $\lambda=1$, divided by $T$, is a solution.
The energy pairing is $2H/(3T)$ for the negative base energy $H$.
All mixed entries vanish by the axial momentum identities and the
scaling law of zero angular momentum, using symmetry of the pairing
matrix, which follows by expanding $\Omega(\M W_i,\M W_j)$.

This diagonal matrix is invertible. No nonzero linear combination of
the $W_i$ modulo $K$ can lie in $K^\Omega$. Thus all four Jordan chains
at multiplier one have length exactly two. This checks the structure
discussed numerically in \cite[Section 4.4]{cfm}. The return and boundary
calculations share the short transition, but use different equations
to recover the angular response.

\begin{center}\small
\begin{tabular}{@{}lrr@{}}
\toprule
Pairing & Full return enclosure & Interpretation\\
\midrule
$\Omega(G_1,W_1)$ & $(-0.225,-0.223)$ & First in-plane axis\\
$\Omega(G_2,W_2)$ & $(0.603,0.605)$ & Second in-plane axis\\
$\Omega(G_3,W_3)$ & $(-0.062,-0.061)$ & Normal axis\\
$\Omega(G_4,W_4)$ & $(-0.137,-0.135)$ & Time and energy\\
\bottomrule
\end{tabular}
\end{center}
\noindent Both grids give these wider bounds even without using the
short boundary equations. Each interval also meets the corresponding
short result or the directly computed energy formula
$H=3|w|^2-5/(2|p|)$.

\newpage
\section{Continuation of the rotating saddle}\label{sec:frame}
The branch with positive slope also describes a saddle in the rotating
choreography space of Section~\ref{sec:rot}. The two frame conventions
have opposite signs and different periods. We give the conversion explicitly.

\begin{theorem}\label{th:frame}
In the normalization of \cite[(1.4)]{sakaguchi}, let $\omega$ be the
frame frequency and use the centre-free spatial choreography space
of period $2\pi$. For $\omega$ sufficiently close to $3/2$, there is an
analytic branch $Q_\omega$ through $q_{\rm rot}$, locally unique up to
time shift and axial rotation. Its index is one and its nullity is two.
Its critical value $\mathcal B(\omega)$ has a strict local minimum at
$3/2$, with
\[
  \mathcal B''(3/2)=\frac{\alpha^{1/3}(4\pi)^2}{6}\,\chi_2
  \in(19.97380,19.97381),
  \qquad \alpha=4\pi/T .
\]
\end{theorem}

\begin{proof}
Keep $U(t)=\exp(\tfrac32 t A_Z)$ fixed, put
$\beta=4\pi(3/2-\omega)$ and let $x=x(\beta e_2)$.
The product of orbital-plane reflection and $\A$ in Section~\ref{slice}
fixes $\beta e_2$ and has spatial part $D_0$. Slice uniqueness therefore
gives $x(t+2s)=GD_0 x(t)$. As in Section~\ref{sec:rot},
\[
 Q_\omega(t)=\alpha^{2/3}U(t)x(t/\alpha)
\]
is a $2\pi$-periodic choreography. With $\tau=t/\alpha$,
\[
 (\partial_t-\omega A_Z)Q_\omega(t)=
 \alpha^{-1/3}U(t)\bigl(\dot x(\tau)+(\beta/T)B_{e_2}x(\tau)\bigr).
\]
The three-body integrand in the original scale is $2s$-periodic
after summing over labels. The rotating action on the generating loop
is thus $\alpha^{1/3}A_{\beta e_2}(x)/6$. The identity holds on the
entire twisted space. Since $x$ is fully critical, $Q_\omega$ is critical.
Evenness of $F$ and $\mathcal B(\omega)=\alpha^{1/3}F(\beta e_2)/6$
give the curvature formula. Cube the positive expression and insert
the box in \eqref{shoot}, Table~\ref{tbl:response} and
$3.14159265<\pi<3.14159266$ to obtain the stated interval.

At $3/2$ the kernel is exactly the two symmetry directions by
Theorem~\ref{rotating}. On their fixed orthogonal complement the
Hessian is invertible, by the compactness argument of Section~\ref{slice}.
The implicit function theorem there gives local uniqueness modulo the
two symmetries, using the same slice construction. The restricted index
stays one by norm continuity. The exact time and axial modes remain
independent and complementary, so the nullity stays two.
\end{proof}

The index three in Table~\ref{tbl:response} allows all $T$-periodic
choreographic variations. The twist here excludes both tilts away from
$e_2$. At the base orbit they are odd under $D_0G^{-1}w(t+2s)$.
The local calculation does not identify a global mountain pass.

\newpage
\section{Reproducing the calculation}\label{sec:replay}
From the directory containing \texttt{main.tex}, run
\mbox{\texttt{python3 -B anc/replay.py}} with Python 3.10 or later and
a C++17 compiler supporting signed 128-bit integers.
The code needs no network, trajectory file or external mathematical package.
It checks file digests, runs the solvers in sequence and compares the
integer logs. The first six rows below refer to \texttt{anc/spectrum}.
The last two refer to \texttt{anc/response}.

\begin{center}\small
\begin{tabular}{@{}lll@{}}
\toprule
Source & Check & Integer logs or input\\
\midrule
\texttt{verify.py} & Shooting and vertical counts &
\texttt{primary.txt}, \texttt{secondary.txt}\\
\texttt{reflection.py} & Phases and reversal parity & \texttt{reflection.txt}\\
\texttt{plane.py} & Twisted planar bound & \texttt{plane.txt}\\
\texttt{total.py} & Planar index & \texttt{total.txt}\\
\texttt{fixed.py} & Fixed spaces & \texttt{fixed.txt}\\
\texttt{certify.cpp} & Shooting, syzygies and shear &
\texttt{certificate.txt}, \texttt{alternate.txt}\\
\midrule
\texttt{response.cpp} & Boundary equations & \texttt{data64.txt}, \texttt{data80.txt}\\
\texttt{returnmap.py} & Rank and pairings & Rebuilt boundary logs\\
\bottomrule
\end{tabular}
\end{center}

\paragraph{Angular calculation.}
The response solver extends the Cartesian propagation of
Section~\ref{sec:shooting} to all twelve centre-free variations.
For each pair difference $d$ with $r=d\cdot d$ and $g=r^{-3/2}$,
the derivative obeys $r\,\delta g=-3g\,\delta r/2$, where
$\delta r=0$ for vertical variations. The same step enclosures
and Taylor remainder apply to the augmented system.
With $(N,m)=(64,13),(80,12)$, both contraction bounds
$\|I-W\Phi'\|_\infty$ are below $0.000007$. The images lie within
$6\cdot10^{-13}$ of $c$ in maximum norm. These image boxes supply
the refined data for the response. The C++ endpoints have spacing
$2^{-54}$ and the Python return map uses $2^{-160}$. The label
coordinates $o,e$ have respective squared lengths $2,6$.

\paragraph{Internal checks.}
In the spectrum directory, \texttt{audit.py} checks interval arithmetic
against rational endpoints, force derivatives against a binomial expansion
and mixed derivatives against polarization. It compares 30 small sparse
inertia calculations with separately assembled dense rational matrices.
The tests in \texttt{audit\_modes.py} add 408 rational checks of planar
matrix bounds and 56 constrained inertia comparisons.
In the response directory \texttt{audit.py} checks arithmetic and
linear solves, including deliberate perturbations of input data.

\paragraph{Limitations and disclosure.}
The arguments assume correct arithmetic, compilation and execution.
The grids share geometric assumptions and input data. Agreement
alone cannot verify the continuum estimates or prove the ODE remainder
bounds. Gueorgui Maissouradze commissioned this study and takes
responsibility for its contents. OpenAI Codex generated the arguments,
code, computational checks and manuscript. Independent human
mathematical review is pending.

\end{document}